\pdfoutput=1
\documentclass[%
reprint,
superscriptaddress,
amsmath,amssymb,
aps,
]{revtex4-2}

\usepackage{graphicx}
\usepackage{dcolumn}
\usepackage{bm}
\usepackage[colorinlistoftodos]{todonotes}
\usepackage{multirow}
\usepackage{xcolor}
\usepackage[none]{hyphenat}
\usepackage{float}

\usepackage[hidelinks]{hyperref}

\begin{document}

\preprint{APS/123-QED}
\title{Modeling the accidental coincidence background for low-energy nuclear-recoil searches with the LUX-ZEPLIN experiment}



\author{D.S.~Akerib}
\affiliation{SLAC National Accelerator Laboratory, Menlo Park, CA 94025-7015, USA}
\affiliation{Kavli Institute for Particle Astrophysics and Cosmology, Stanford University, Stanford, CA  94305-4085 USA}

\author{A.K.~Al Musalhi}
\affiliation{University College London (UCL), Department of Physics and Astronomy, London WC1E 6BT, UK}

\author{B.J.~Almquist}
\affiliation{Brown University, Department of Physics, Providence, RI 02912-9037, USA}

\author{C.S.~Amarasinghe}
\affiliation{University of California, Santa Barbara, Department of Physics, Santa Barbara, CA 93106-9530, USA}

\author{A.~Ames}
\affiliation{SLAC National Accelerator Laboratory, Menlo Park, CA 94025-7015, USA}
\affiliation{Kavli Institute for Particle Astrophysics and Cosmology, Stanford University, Stanford, CA  94305-4085 USA}

\author{T.~Anderson}
\affiliation{Lawrence Berkeley National Laboratory (LBNL), Berkeley, CA 94720-8099, USA}

\author{T.J.~Anderson}
\affiliation{SLAC National Accelerator Laboratory, Menlo Park, CA 94025-7015, USA}
\affiliation{Kavli Institute for Particle Astrophysics and Cosmology, Stanford University, Stanford, CA  94305-4085 USA}

\author{N.~Angelides}
\affiliation{University of Zurich, Department of Physics, 8057 Zurich, Switzerland}

\author{H.M.~Ara\'{u}jo}
\affiliation{Imperial College London, Physics Department, Blackett Laboratory, London SW7 2AZ, UK}
\affiliation{STFC Rutherford Appleton Laboratory (RAL), Didcot, OX11 0QX, UK}

\author{J.E.~Armstrong}
\affiliation{University of Maryland, Department of Physics, College Park, MD 20742-4111, USA}

% ...

\collaboration{The LZ Collaboration}




\date{\today}

\begin{abstract}
We describe a data-driven methodology to accurately model the background from accidental coincidences of charge and light signals in dual-phase xenon time projection chambers. Events of this type form the dominant background in searches for rare, low-energy nuclear recoils (NRs), such as those from light dark matter or $^8$B solar neutrinos via coherent elastic neutrino-nucleus scattering (CE$\nu$NS). Our approach accounts for the correlated time variation of isolated scintillation and electroluminescence signals, which are directly related to the rates of single photoelectrons and electrons in these detectors. This modeling technique was successfully applied to the recent 5.7 tonne-year science run of the LUX ZEPLIN (LZ) dark matter experiment and was critical in setting world-leading limits on dark matter-nucleon interactions for masses between 5 and 9 GeV/c$^2$, as well as in obtaining evidence of $^8$B CE$\nu$NS at 4.5$\sigma$ statistical significance. The ability to accurately model accidental coincidence backgrounds is vital for achieving the lower energy thresholds targeted by current and future liquid xenon detectors.

\end{abstract}

\maketitle


\section{\label{sec:Introduction}Introduction}

Overwhelming cosmological and astrophysical evidence indicates that an unknown form of matter, so-called dark matter, is the dominant mass component in the universe. Understanding the nature of this dark matter is one of the most critical challenges in contemporary particle physics. The Weakly Interacting Massive Particle (WIMP) remains one of the best-motivated dark matter candidates, prompting the development of increasingly sensitive direct detection experiments~\cite{akerib2022snowmass2021cosmicfrontierdark, Roszkowski2018WIMPdarkmattercandidatesand_searches}. The LUX-ZEPLIN (LZ) experiment, described in detail in Refs.~\cite{mount2017luxzeplinlztechnicaldesign, akerib2020LZEXP}, is the world's largest dual-phase xenon time projection chamber (TPC) primarily optimized to observe the recoil signature from a WIMP scattering off a xenon nucleus. LZ is also sensitive to other rare processes both within and beyond the Standard Model ~\cite{PhysRevC.102.014602, PhysRevC.104.065501, PhysRevD.104.092009}.  Many of these channels, including low-mass dark matter scattering near threshold, are low-energy nuclear recoil interactions where accidental coincidences of charge and light signals are the dominant background.

The LZ detector is situated nearly a mile beneath the Earth’s surface at the Sanford Underground Research Facility (SURF) in Lead, South Dakota, using the rock overburden for passive shielding against cosmic rays~\cite{heise2022sanfordundergroundresearchfacility}. The LZ TPC contains 7 tonnes of active liquid xenon (LXe), which serves as both the target and the detection medium. The xenon volume contains four stainless steel mesh electrode grids: the anode just above the liquid surface, the gate below it, and the cathode and bottom grids. An interaction within the LXe produces two signals: prompt scintillation light (S1) and delayed electroluminescence light (S2). The latter is generated when ionization electrons drift in the presence of an electric field supplied by the grids to the liquid surface and are extracted into a thin layer of xenon gas. In LZ, these signals are collected by two arrays of 3-inch photomultiplier tubes (PMTs) at the top and bottom of the TPC. The ratio of S2 to S1 provides powerful discrimination between nuclear recoil (NR) events expected from dark matter interactions and the more abundant electron recoil (ER) backgrounds. Furthermore, the time delay between S1 and S2 provides the vertical coordinate of the interaction, while the S2 PMT hit pattern offers transverse position reconstruction, enabling the use of a low-background inner fiducial volume (FV) that is shielded against radioactive backgrounds. To further increase background rejection in LZ, the TPC is nested within an anti-coincidence veto system, targeting neutrons and gamma rays~\cite{Skinpaper, LZWS2022}. Corrections are applied to the position and time-dependent responses of S1 and S2 signals in LZ using $^{222}$Rn and $^{218}$Po $\alpha$-decays from the \textit{in-situ} detector radioactivity~\cite{LZWS2024, akerib2025searcheslightdarkmatter}. The corrected signals are referred to as S1c and S2c, both of which are in units of photons detected (phd).

Accidental coincidence backgrounds arise when isolated S1 (iS1) and isolated S2 (iS2) pulses, originating from different energy depositions or instrumental effects, are paired within the maximum electron drift time of the TPC to form false single-scatter (SS) events. The successful mitigation of radiogenic backgrounds~\cite{LZScreeningPaper2020, LZBackgroundsPaper2023, aalbers2025flowdependenttagging214pbdecays}—a critical achievement of current-generation dark matter searches—has left accidental coincidences as a leading residual background. While they remain on par with radiogenic $^{214}\text{Pb}$ electronic recoil leakage in standard high-mass WIMP searches ($\gtrsim 10\text{ GeV}/c^2$), accidental coincidences constitute the dominant remaining background at low energies ($\lesssim 10\text{ GeV}/c^2$)~\cite{LZBackgroundsPaper2023, akerib2025searcheslightdarkmatter, XENONB82024, PANDAX4TB82024}.


Since the relative sizes of the iS1s and iS2s comprising accidental events are not governed by the LXe micro-physics of a shared energy deposition, their distribution extends across the full S1--S2 parameter space. Even so, accidentals may, by chance, imitate true nuclear recoils. The accidental rate is observed to increase rapidly at lower equivalent recoil energies, where it becomes the dominant background in searches for light dark matter and $^8$B solar neutrinos via coherent elastic neutrino nucleus scattering (CE$\nu$NS), which produce signals below $5 \text{ keV}_\text{nr}$~\cite{akerib2025searcheslightdarkmatter}. A significant analysis effort has been made to reduce this rate, yet accidentals persist in science data. The discovery potential of future low-energy searches is therefore inextricably linked to our ability to model these events.

Historically, the accidental background has been modeled by selecting iS1s and iS2s, pairing them randomly to create synthetic events with uniformly-assigned drift times, then applying equivalent data selections to those used in physics searches~\cite{LUX2017, XENON1T2019, PANDAXII2016}. More recently, pairing has been performed at the waveform level, which allows the pulses surrounding iS1s and iS2s to be preserved and consequently reduces systematic uncertainties associated with the reconstruction algorithms used~\cite{LZBackgroundsPaper2023, XENONBackgrounds2024, PANDAX4TB82024}. Although this technique has been largely effective in previous searches, random pairing implicitly assumes that the rates and size distributions of iS1s and iS2s are uncorrelated. We show that this assumption breaks down at equivalent energies below 5 $\text{ keV}_\text{nr}$, where instrumental sources dominate. Robust modeling in this regime therefore requires an improvement to the pairing algorithm, which affects the total rate and spectral shape of the accidental background.

The technique introduced in this paper was successfully applied in the analysis of LZ's recent 5.7 tonne-year science run (WS2025). This analysis established world-leading constraints on spin-independent and spin-dependent-neutron dark matter-nucleon interactions for masses from $5\text{--}9\text{ GeV}/c^2$, while simultaneously performing a measurement of nuclear recoils from solar $^8$B neutrinos via $\text{CE}\nu\text{NS}$, rejecting the background-only hypothesis with a statistical significance of $\mathbf{\text{4.5}\sigma}$~\cite{akerib2025searcheslightdarkmatter}. This modeling technique is broadly applicable and comes at a critical time for current and next-generation LXe detectors, which require a thorough understanding of such backgrounds. This paper is organized as follows: Section~\ref{sec:ACBackground} describes the origins of accidental-type backgrounds and provides details on the selections used to remove them from science data. Section~\ref{sec:Model} discusses our general data-driven modeling technique, while Section~\ref{sec:Application} details its application to LZ-specific data. Section~\ref{sec:LowEnergyRecoilResults} presents validation studies confirming the model's reliability across diverse detector environments. We then describe how this framework is implemented in the LZ WS2025 analysis to generate the final accidental background prediction, before concluding with an evaluation of the impact of the pairing method used in this analysis. Finally, Section~\ref{sec:Summary} provides a summary and the scope of the model for next-generation dark matter detectors.

\section{\label{sec:ACBackground} The accidental coincidence background}

\subsection{\label{sec:ACSources} Sources of isolated S1s and S2s}

There are numerous physical sources of iS1s and iS2s in LXe TPCs. In LZ, the majority that contribute to accidental events with equivalent energies above $5 \text{ keV}_\text{nr}$  originate from real energy depositions in which only one of the S1 or S2 is detected. In this regime, iS1s typically correspond to events that occur in charge-insensitive regions of the TPC. The most prominent of these is the reverse-field region (RFR), which consists of LXe below the cathode with a downward-pointing electric field~\cite{LinehanLZgrids2021, mount2017luxzeplinlztechnicaldesign}. iS1s also arise from charge-insensitive pockets near the TPC walls~\cite{LinehanLZgrids2021, mount2017luxzeplinlztechnicaldesign}. Additionally, many iS2s in this regime consist of events near the extraction region with $\mu$s-scale drift times, in which the S1 and S2 pulses cannot be separately resolved by LZ's reconstruction software~\cite{LZWS2024} and appear as a single S2. iS2s are also produced by radiogenic emission from the gate and cathode grids~\cite{LZ_radon_bg}.

\begin{figure}[b] 
\includegraphics[width=.47\textwidth]{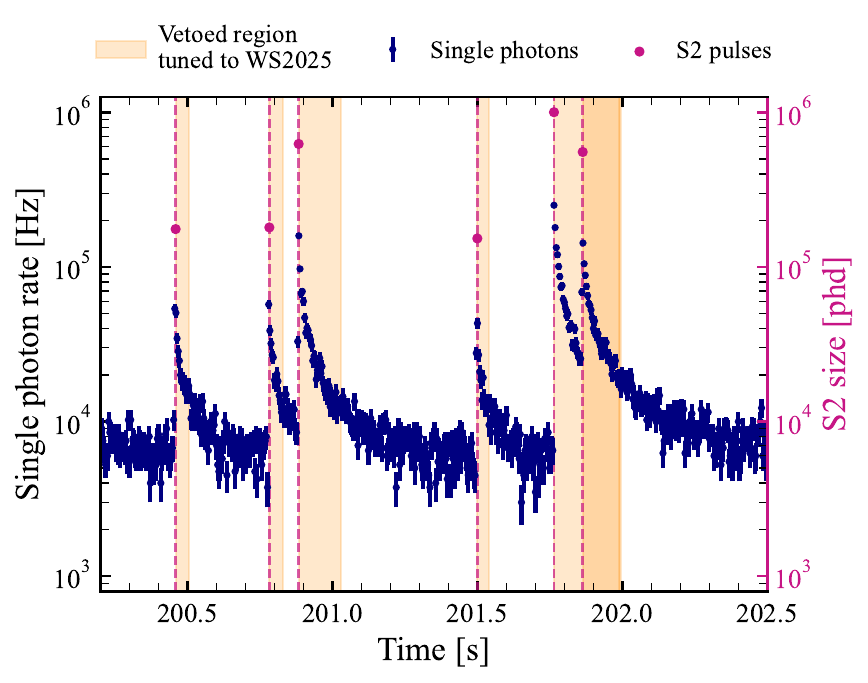}
\caption{\label{fig:ETrainTimeDep} Detector SPE rates for 2.3 seconds of data during typical science conditions. Progenitor S2s from high-energy interactions, marked with pink points, produce elevated SPE (and SE) rates that fully decay after less than a second. A temporal veto, shaded in orange, is applied directly following these S2s to remove the highest-rate periods, which contain an elevated rate of iS1s and iS2s~\cite{akerib2025searcheslightdarkmatter}. Moderate fluctuations in SPE rate remain even after the veto is applied.}
\end{figure}

In contrast, the majority of iS1s and iS2s that contribute to events with equivalent energies below $5 \text{ keV}_\text{nr}$ are due to spurious instrumental effects that produce pulses mistakenly classified as a true S1 or S2. An important contributor is an elevated rate of single photoelectrons (SPEs) and single electrons (SEs) in the TPC following large S2 ``progenitor" pulses, an effect observed in previous and current LXe TPCs~\cite{Edwards2007nj, Santos2011, Aprile2014, PhysRevD.102.092004, LZ:2025mmr}. The physical mechanism behind this effect is under active investigation, with material fluorescence induced by xenon S2 light a leading candidate for the SPE component~\cite{QuartzFluorescence}. Initial SPE and SE rates are roughly proportional to the progenitor size, and decay to baseline values after less than a second. This is illustrated for the SPE rate in Fig.~\ref{fig:ETrainTimeDep}, and an equivalent trend is shown for the SE rate in Ref.~\cite{LZ:2025mmr} by averaging over many events. Due to the few-Hz rate of high-energy events in LZ, instantaneous SPE and SE rates are elevated for a significant fraction of the total exposure time. This produces a correlated, time-varying increase in the rates of small iS1s and iS2s from the pileup of SPEs and SEs within an effective pulse identification window.

\begin{figure}[b] 
\includegraphics[width=.47\textwidth]{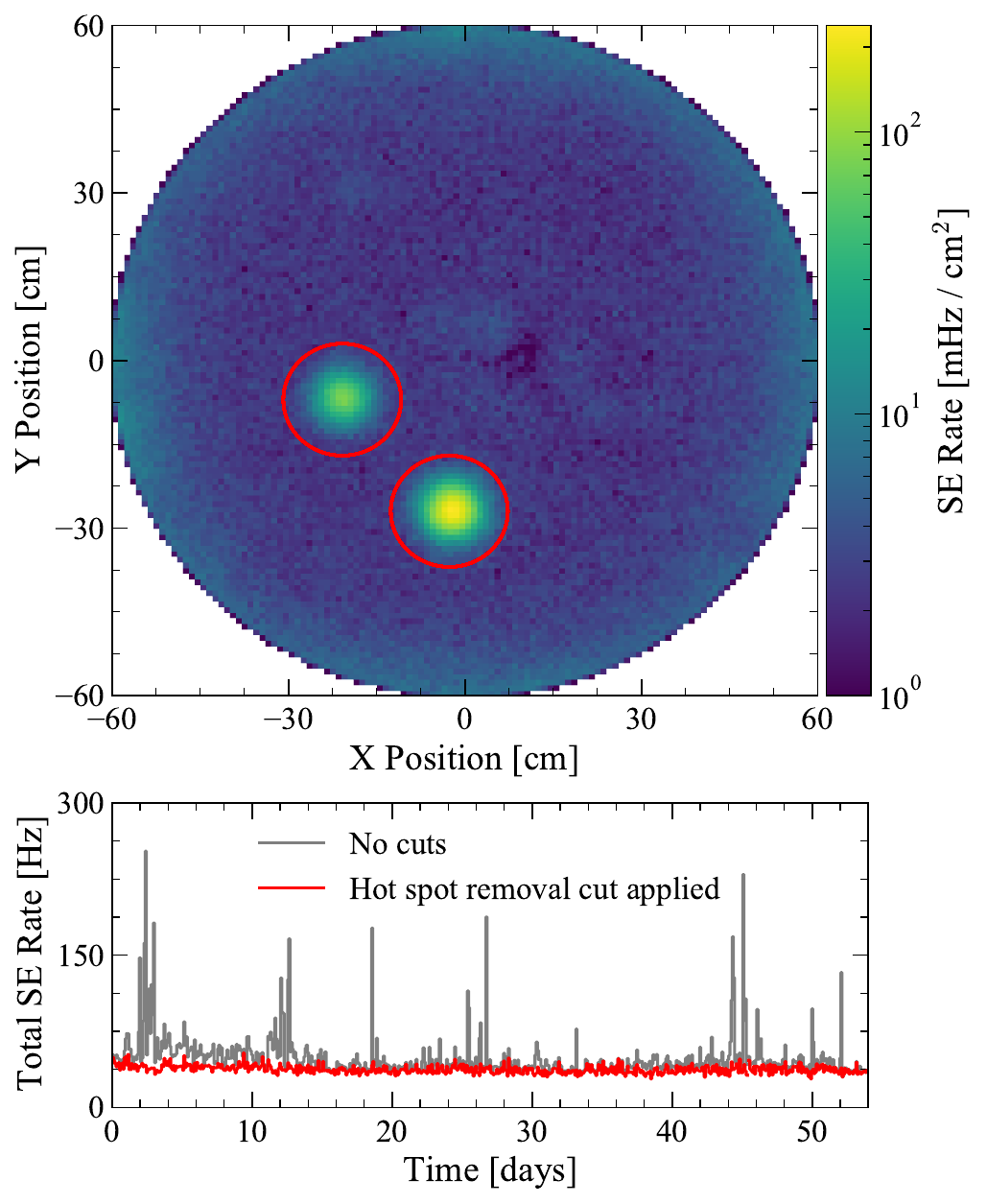}
\caption{\label{fig:HotspotXY} Detector SE rates for 60 days of data during LZ's WS2025 science campaign. A radial cut at 60 cm is applied, which removes SEs from wall events. Clustering in the XY-position of SEs (top) indicates the presence of two distinct grid emission hot spots during this period. These hot spots produce temporally elevated detector SE rates (bottom, gray), which are effectively mitigated following a spatio-temporal exclusion (red).}
\end{figure}

We also observe an increase in the rate of single (Fig.~\ref{fig:HotspotXY}) and few-electron bursts originating from the gate and cathode grids. These grid emission ``hot spots" exhibit unpredictable behavior, with significant variability in duration, total rate, and the fraction of emitted SEs vs. few-electrons~\cite{LZ:2025mmr}. Hot spots increase the iS2 rate, either through SE pileup or directly through few-electron emission. Elevated SPE rates have also been observed in LZ during particularly intense hot spot periods, increasing the iS1 rate through pileup. In addition, hot spots increase the iS1 rate via the ``stinger'' effect~\cite{LinehanLZgrids2021}, a spatially-dependent phenomenon that arises from the slight XY-misalignment of the gate and anode grid wires in the detector. When the grids are misaligned, electrons that transit the extraction region may overshoot the anode wire, turn back, and collide with the anode from above. This produces a short burst of scintillation light, which is often misclassified as an S1, immediately following an SE or small S2. 

\subsection{\label{sec:ACCuts} Cuts targeting accidental events}

LZ employs two sets of selection criteria to remove accidental events from the final datasets used for physics searches~\cite{LZWS2024, akerib2025searcheslightdarkmatter}. The first set consists of time-based exclusions, which remove periods with a high rate of instrumental backgrounds. A temporal veto is applied following large S2s (Fig.~\ref{fig:ETrainTimeDep}), after which detector SPE and SE rates are elevated as discussed in Sec.~\ref{sec:ACSources}. The veto duration increases with the size of the progenitor S2 and is optimized for signal sensitivity, resulting in a 16\% reduction in total exposure time~\cite{akerib2025searcheslightdarkmatter}. Moderately-elevated rates remain after veto application, indicating residual correlated variation in the rates and area spectra of iS1s and iS2s. A spatio-temporal hot spot exclusion is also applied, which removes events with S2s occurring in the midst of single- and few-electron bursts as described in Sec.~\ref{sec:ACSources}. The top panel of Fig.~\ref{fig:HotspotXY} shows clustering in the XY-distribution of SEs over a selected 60-day period, while the bottom panel displays the total SE rate as a function of time before and after removing pulses that occur at excluded times and XY-positions. The SE rate is averaged over two-hour intervals, which renders it insensitive to the effect of progenitor S2s. After removing excluded pulses, the SE rate appears constant over this time scale, which indicates minimal remaining hot spot activity. This exclusion removes an additional 2$\%$ of the total exposure~\cite{akerib2025searcheslightdarkmatter}. 

The second set of criteria selects SS events based on the properties of individual S1 and S2 pulses~\cite{LZWS2024, akerib2025searcheslightdarkmatter}. A cut on the maximum S1 signal fraction in a single PMT is applied, which targets S1s in the gas or RFR, where the energy deposition occurs near the top or bottom PMT array. Additional cuts are applied on S2 variables that distinguish events which occur in the gas or near the liquid surface, including width, amplitude, and rise time, as well as the relative S2 response from the top vs. bottom PMT array. These pulse-based cuts effectively remove accidental events composed of sufficiently large iS1s/iS2s: their combined rejection efficiency is 99.5\% above $5 \text{ keV}_\text{nr}$~\cite{LZWS2024}. However, they have reduced discrimination power at lower equivalent energies due to the increased importance of statistical fluctuations in the PMT responses. 

The WS2025 region-of-interest (ROI) is restricted to 2 phd $<$ S1c $<$ 15 phd and  3.5$e^-$~$<$~S2~$<$~14.5$e^-$ (1$e^-$ = 44.5~phd), with an additional 3-fold PMT coincidence requirement for S1s~\cite{akerib2025searcheslightdarkmatter}. This corresponds to an approximate energy range of 1--6 $\text{ keV}_\text{nr}$, which means that a significant fraction of accidental events in this ROI are composed of instrumental iS1s and iS2s. As detailed in Sec.~\ref{sec:Model}, the correlated, time-varying rates of these pulses necessitate the construction and validation of an improved low-energy accidental background model.

\section{\label{sec:Model} Modeling technique}

\subsection{\label{sec:TimeDep} Time dependence}

Consider a time-varying rate of accidental events $r_{ac}(t)$. Assuming that the average time between iS1s and iS2s is much longer than the maximum TPC drift time $t_{max}$, we approximate 
\begin{equation}
r_{ac}(t) \simeq \epsilon(t) r_{\text{iS1}}(t) r_{\text{iS2}}(t) t_{max}, 
\label{eq:ACRate}
\end{equation}
where $r_{\text{iS1}}(t)$ is the instantaneous iS1 rate, $r_{\text{iS2}}(t)$ is the iS2 rate, and $\epsilon(t)$ is the pulse area-averaged SS classification efficiency. The total number of accidental events accumulated over exposure time $T$ is therefore
\begin{equation}
N_{ac} = t_{max} \int_{0}^{T} \epsilon(t) r_{\text{iS1}}(t) r_{\text{iS2}}(t) dt.
\label{eq:ACTotal}
\end{equation}
If $\epsilon(t)$, $r_{\text{iS1}}(t)$, and $r_{\text{iS2}}(t)$ are mutually uncorrelated, the right-hand side is simply the product of the averages $\left< \epsilon \right>\left< r_{\text{iS1}} \right>\left< r_{\text{iS2}} \right> t_{max} T$. This condition is satisfied for accidentals with equivalent energies above $5 \text{ keV}_\text{nr}$, where the majority of iS1s and iS2s originate from real energy depositions. While collecting science data, the rate of background events that produce S1s and S2s with sizes characteristic of dark matter SS is stable, so we expect the rates of associated iS1s and iS2s to follow.

In contrast, the rates of instrumental iS1s and iS2s contributing to accidentals with equivalent energies below $5 \text{ keV}_\text{nr}$ are strongly correlated and time-varying. Thus $\left< r_{\text{iS1}} r_{\text{iS2}}\right> \neq \left< r_{\text{iS1}}\right> \left< r_{\text{iS2}}\right>$, so the accidentals rate cannot be determined from the average isolated pulse rates. Moreover, iS1s and iS2s that occur during high-rate periods are biased toward lower areas due to the dominant production mechanism at those times: direct pileup of SPEs and SEs, as well as few-electron grid emission. These pulses are more likely to contribute to accidental events than those occurring during low-rate periods, so they will be under-represented in a model constructed via random pairing compared to the true accidentals distribution. Even with an independent model normalization, as in Ref.~\cite{LZWS2024}, this leads to an underprediction of accidentals with equivalent energy less than $5 \text{ keV}_\text{nr}$. Although time-based exclusions (Sec.~\ref{sec:ACCuts}) remove most of the highest-rate periods, pileup is inherently probabilistic and instrumental sources cannot be completely mitigated without drastically reducing exposure time.

\subsection{\label{sec:EnvMatched} Environment-matched pairing}

To construct an accurate model below $5 \text{ keV}_\text{nr}$, it is necessary to account for correlated fluctuations in the rates of iS1s and iS2s. However, since these fluctuations occur on time scales of ms to seconds, and the average iS1 and iS2 rates in current-generation LXe TPCs are on the order of Hz and tens of mHz, respectively~\cite{XENONB82024, XENONBackgrounds2024}, there are insufficient statistics available to compute these rates with the necessary time granularity to capture the full effect of their correlation. This issue can be resolved by parameterization using a set of quantities that sufficiently determine the rates and area distributions of isolated pulses and are computable with the desired time granularity. For an arbitrary set of parameters $\vec{r}$, this means that all iS1s and iS2s occurring at fixed $\vec{r}$ are equally likely to contribute to accidental events. We perform pairing using iS1s and iS2s drawn from the same region in $\vec{r}$-space, which ensures realistic area combinations and SS classification efficiency, since the S1s and S2s in real accidental events occur at equivalent $\vec{r}$ by definition. Since these parameters typically describe the detector conditions, or environment, in which iS1s and iS2s occur, we refer to this technique as ``environment-matched pairing".

Using this parameterization, the total number of accidental events is
\begin{equation}
N_{ac} = t_{max} \int_{\vec{r}} \epsilon(\vec{r}) r_{\text{iS1}}(\vec{r}) r_{\text{iS2}}(\vec{r}) T(\vec{r}) d\vec{r},
\label{eq:ACParam}
\end{equation}
where $T(\vec{r})$ is the cumulative time spent at $\vec{r}$. Since $r_{\text{iS1}}(\vec{r})$ is constant at fixed $\vec{r}$, it can be re-expressed as $N_{\text{iS1}}(\vec{r})/T(\vec{r})$, where $N_{\text{iS1}}(\vec{r})$ is the total number of iS1s that occur at $\vec{r}$ over the complete exposure. In this way, sufficient statistics are accumulated to accurately determine $r_{\text{iS1}}(\vec{r})$, which is not possible for $r_{\text{iS1}}(t)$. Treating $r_{\text{iS2}}(\vec{r})$ equivalently, we can rewrite Eq.~\ref{eq:ACParam}
as
\begin{equation}
N_{ac} = t_{max} \int_{\vec{r}} \epsilon(\vec{r}) \frac{N_{\text{iS1}}(\vec{r}) N_{\text{iS2}}(\vec{r})}{T(\vec{r})} d\vec{r},
\label{eq:ACObserve}
\end{equation}
which provides the total number of expected accidental events in terms of parameterized observables. Eq.~\ref{eq:ACObserve} may be understood heuristically as applying a ``pairing weight" $N_{\text{iS1}}(\vec{r})/T(\vec{r}) = r_{\text{iS1}}(\vec{r})$ to each iS2 based on how likely an iS1 is to occur within the preceding maximum TPC drift time. As intended, iS2s that occur during periods of higher $r_{\text{iS1}}$ are sampled more often compared to random pairing.

Weighted pairing of iS1s and iS2s can be implemented via the following procedure:
\begin{enumerate}
  \item Select iS1s and iS2s from the desired exposure.
  \item Develop a set of parameters $\vec{r}$ that determine the relevant characteristics of these pulses. Compute $\vec{r}$ for each iS1 and iS2, as well as $T(\vec{r})$.
  \item Define an initial binning in $\vec{r}$ and total (large) number of synthetic accidental events $N_{pairs}$ to produce. Within each $\vec{r}$-bin, $N_{pairs}$ follows the form of the integrand in Eq.~\ref{eq:ACObserve}:
  \begin{equation}
  N_{pairs}(\vec{r}) = k\frac{N_{\text{iS1}}(\vec{r}) N_{\text{iS2}}(\vec{r})}{T(\vec{r})},
  \label{eq:ACPairs}
  \end{equation}
  where $k$ is a scaling constant that ensures the desired total number of events are produced.
  \item If necessary, adjust the $\vec{r}$-binning such that there are enough pulses in each bin to construct $N_{pairs}(\vec{r})$ unique pairs, which requires $T(\vec{r}) > k$.
  \item Within each $\vec{r}$-bin, randomly combine iS1s, iS2s, and their surrounding pulses at the waveform level to produce $N_{pairs}(\vec{r})$ synthetic events.
  \end{enumerate}
  
  We apply the same reconstruction algorithms used for real data to these synthetic events. After scatter classification, there are $N_{ss}(\vec{r}) = \epsilon(\vec{r})N_{pairs}(\vec{r})$ SS events in each bin.
  Finally, we normalize the model to determine $N_{ac}$. This can be performed directly by computing
  \begin{equation}
  N_{ac} = \frac{t_{max}}{k} \sum_{\vec{r}} N_{ss}(\vec{r}),
  \label{eq:ACNumber}
  \end{equation}
  or with an independent accidentals sideband.

The relationship between $N_{pairs}$, $T(\vec{r})$, and $k$ in Eq.~\ref{eq:ACPairs} implies a compromise between model accuracy and precision. In the absence of additional restrictions, maximizing $N_{pairs}$ is desirable to ensure a sufficiently smooth model distribution in the chosen inference space after all selection criteria are applied. However, since $N_{\text{iS1}}(\vec{r})$, $N_{\text{iS2}}(\vec{r})$, and $T(\vec{r})$ are fixed for a given exposure and binning, this can only be achieved by increasing $k$, which eventually violates the pairing condition $T(\vec{r}) > k$. A coarser binning in $\vec{r}$ must then be defined to increase the minimum $T(\vec{r})$ and re-establish the condition. This in turn increases the variation in iS1/iS2 characteristics within $\vec{r}$-bins and introduces potential systematic error in the model. An LZ-specific method to correct for this effect is described in Sec.~\ref{sec:Weighting}.

Since both prominent sources of correlated variation in $r_{\text{iS1}}(t)$ and $r_{\text{iS2}}(t)$ are directly tied to the detector SPE and SE rates, we choose to parameterize the time-dependence of the accidentals rate in terms of the instantaneous rate combination $\vec{r} = \left ( r_{spe}(t), r_{se}(t)\right )$. These rates are feasible to compute with sufficient granularity, since $r_{spe}$ is $O$(10 kHz) and $r_{se}$ is $O$(100 Hz) during the acquisition of science data. Due to the variable fraction of SEs vs. multi-electron emission in individual hot spot flare-ups (Sec.~\ref{sec:ACCuts}), the iS2 rate may vary at a given SE rate, but this is verified to be a subdominant effect after the application of the spatio-temporal hot spot exclusion. In general, additional parameters may be necessary to fully characterize the properties of iS1s and iS2s in other LXe TPCs. For example, a strongly time-varying background event rate in the ROI (not observed by LZ as discussed in Sec.~\ref{sec:TimeDep}) introduces correlated variation in the rates of iS1s and iS2s originating from real energy depositions, and can be accounted for by some additional parameter $r_{evt}(t)$.

We note that a low-energy accidental background model utilizing weighted pairing similar to Eq.~\ref{eq:ACPairs} has been employed in Ref.~\cite{XENONB82024}. This model uses parameters $\vec{r} = \left[\text{log}(\text{S2}_{pre}/\Delta t_{pre}), \sqrt{\text{log}(\text{S2}_{pre})^2 + \text{log}(\Delta t_{pre})^2}\right]$~\cite{Axidence}, where $\text{S2}_{pre}$ is the area of the most influential recent large S2 and $\Delta t_{pre}$ is the time between that S2 and the isolated pulse of interest. Although this parameterization does capture the elevated accidentals rate following individual S2s, the detector SPE and SE rates provide an improved characterization because they account for time periods with more than one influential S2, as well as other phenomena including grid emission hot spots.

\section{\label{sec:Application} Application to LZ data}

The environment-matched pairing technique described in Sec.~\ref{sec:EnvMatched} was adapted to fit the structure and characteristics of LZ science data. Considerations were made to accommodate triggered data with fixed event windows, as well as limited iS1 and iS2 statistics at high SPE rates.

\subsection{\label{sec:Pairing} Computation of $N_{pairs}(\vec{r})$}

We aim to select a representative sample of iS1s and iS2s that contribute to accidental events. Pulses in the TPC are first classified as S1 or S2 based on their hit pattern and pulse shape~\cite{LZWS2022}. iS1s are subsequently defined as S1s that are not followed by an S2 within the maximum TPC drift time, and conversely for iS2s. Additional selection criteria, detailed in the following paragraphs, are applied to emulate the structure of LZ data and reconstruction algorithms. 

LZ utilizes a triggered data acquisition system, with a TPC trigger and an external random trigger at $\sim$5 Hz to monitor the detector background and health~\cite{aalbers2024dataacquisitionlzdark}. The TPC trigger achieves 95\% efficiency for S2s larger than 3.5 extracted electrons~\cite{akerib2025searcheslightdarkmatter}. S1s relevant to light dark matter/$^8$B CE$\nu$NS searches ($<15$ phd, or $1/3$ mean SE area) do not initiate a triggered event. For each trigger, all pulses in an event window extending [-2.2, +2.5] ms about the trigger time are recorded, which is greater than the maximum TPC drift time of 1.05 ms and thus captures all physically-related pulses. Scatter classification is performed within single event windows based on the number, order, and relative sizes of S1s and S2s within that event window. In particular, events with more than one S1 or S2 may still be classified as SS if all but a single valid pair of pulses are identified as spurious signals. Additionally, classification is drift time agnostic, which allows accidental events with S1-S2 separation longer than 1.05 ms to be classified as SS~\cite{akerib2025searcheslightdarkmatter}. These unphysical-drift-time (UDT) events form a pure accidentals sideband, independent from datasets used for physics searches.

We choose to only select iS1s and iS2s from unpaired events, which excludes UDTs. This ensures that future model-data comparisons, described in Section~\ref{sec:LowEnergyRecoilResults}, do not contain overlapping pulses. Since scatter classification considers all S1s and S2s within an event window, events containing multiple isolated pulses are only used once. Consequently, complete event windows containing at least one iS1 or iS2, rather than individual pulses as prescribed in Sec.~\ref{sec:EnvMatched}, are used as model inputs. The resulting difference in the definitions of $N_{\text{iS1}}$ and $N_{\text{iS2}}$ is absorbed by $\epsilon(\vec{r})$. Additionally, since small iS1s do not initiate a trigger, they should be distributed uniformly in time within event windows. We therefore require iS1 inputs to be random-triggered, while iS2 input events are allowed from all trigger types.

Time-based exclusions are applied to the first iS1 or iS2 in each input event before pairing, as they cannot be applied accurately after pairing if one input event comes from an excluded period while the other does not. A cut is also applied to remove stinger S1s, as our model does not currently account for spatially-dependent isolated rates. After all selections, iS1s are observed to be uniformly-distributed in event windows as desired, with 96\% of input events containing a single iS1. The first iS2 is at the trigger time in 88\% of input events; iS2s away from the trigger are typically smaller than 3.5 electrons and in random-triggered events.

\begin{figure} 
\includegraphics[width=.47\textwidth]{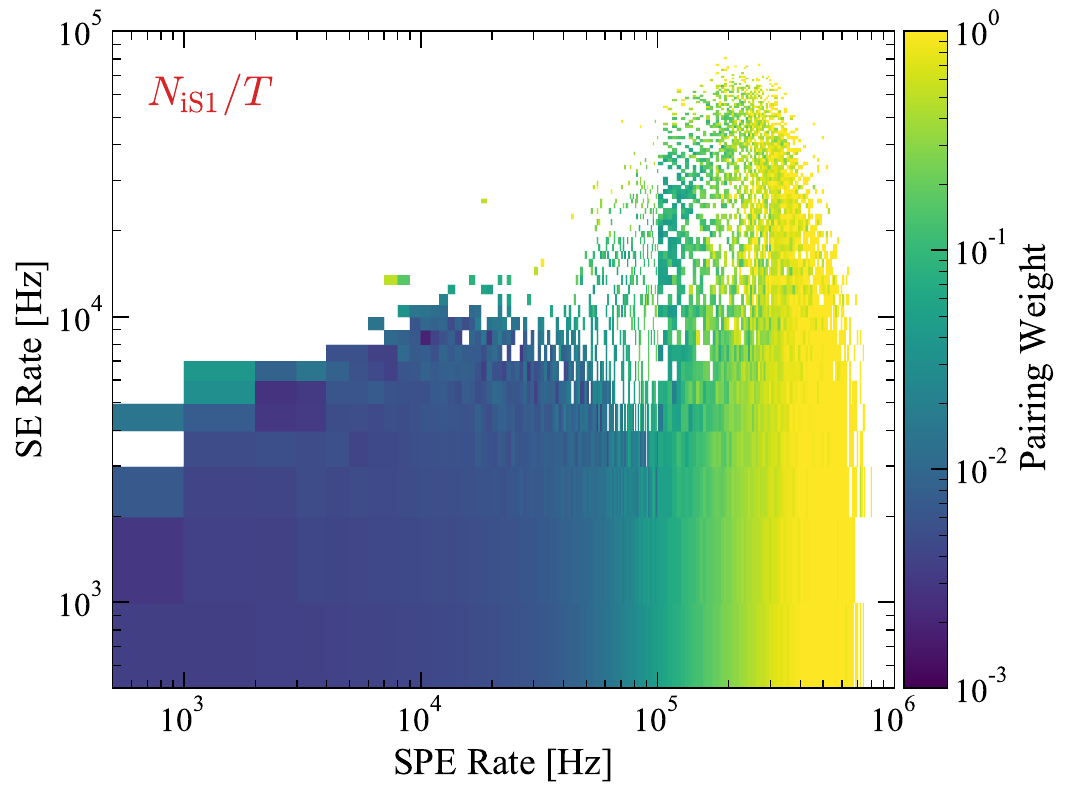}
\caption{\label{fig:PairingInputs} Pairing weights for the WS2025 exposure as a function of $\left ( r_{spe}, r_{se} \right )$. Pairing weights increase from $0.4\%$ during average conditions to $\sim 100\%$ at high SPE rates, but are only weakly-dependent on SE rate at fixed SPE rate. The SPE and SE bins shown here are later algorithmically merged to ensure sufficient input events in each bin to produce $N_{pairs}(\vec{r})$ unique events.}
\end{figure}

To avoid bias introduced by elevated SPE/SE rates following triggered S2s, we compute $r_{spe}$ and $r_{se}$ in the first ms of each input event window. $T\left ( r_{spe}, r_{se} \right)$ is determined by computing the first-ms rates of random-triggered unpaired events. The pairing weight $N_{\text{iS1}}/T$ is therefore the fraction of random event windows containing at least one iS1, which we refer to as S1 occupancy. 
Pairing weights for the WS2025 exposure~\cite{akerib2025searcheslightdarkmatter} are shown in Fig.~\ref{fig:PairingInputs}; even after time-based exclusions, input events occur at SPE rates above 100 kHz, where the rate of pileup iS1s is several orders of magnitude higher than at typical detector conditions.

Based on models constructed for previous searches~\cite{LZWS2024}, small-scale pairing tests, and the UDT sideband, we estimate $N_{pairs} = 160$ million to produce a smooth accidentals distribution in the WS2025 ROI after the application of pulse-based cuts. $N_{pairs}(\vec{r})$ is computed using Eq.~\ref{eq:ACPairs}; with the binning shown in Fig.~\ref{fig:PairingInputs}, $T(\vec{r})<k$ in high-rate bins and there are insufficient input events to produce the desired number of pairs. To resolve this issue, SPE and SE bins are algorithmically merged until each bin contains enough events. After merging, there are 46 SPE bins and 5 SE bins remaining. The final SE binning is particularly coarse due to the lack of iS1 input events at elevated SE rates, where random triggers are precluded by a high S2 trigger rate. However, coarse binning is sufficient under the assumption that iS1 characteristics are only weakly-dependent on SE rates after pre-pairing cuts. This is supported by the pairing weight histogram (Fig.~\ref{fig:PairingInputs}), which shows constant S1 occupancies, and therefore iS1 rates, across a range of SE rates at a fixed SPE rate.

\subsection{\label{sec:EventBuilding} Event building}

Within each merged $\vec{r}$-bin, iS1 and iS2 inputs are paired randomly to generate unique synthetic accidental events. Surrounding waveform environments are combined using the ChopStitch framework as in Ref.~\cite{LZBackgroundsPaper2023}. A split point is set 10 $\mu$s before the first S2 in the iS2 input event; all waveforms before the split point are copied from the iS1 input, and all waveforms after from the iS2 input.

At a constant iS1 rate, an iS2 occurring later in an event window is more likely to be preceded by an iS1, thereby forming an accidental event. This behavior is emulated by our combination procedure: if the input iS1 occurs after the first input iS2, it will not be copied into the ChopStitch event window and the resulting event will not be classified as SS. We also verify accuracy in various edge cases where the event window contains more than one iS1 and/or iS2. After classification, SS events are selected to contribute to our accidental background model. Both physical-drift-time (PDT) and UDT events are produced, which allows for direct comparison with UDT data to determine the model normalization.

\subsection{\label{sec:Weighting} Post-ChopStitch event weighting}

As discussed in Sec.~\ref{sec:Pairing}, we can reasonably assume that iS1 characteristics are independent of SE rate at fixed SPE rate, so coarse SE binning is acceptable. However, both iS1s and iS2s depend strongly on SPE rate, which means that pulses in merged SPE bins are not equally likely to contribute to accidental events. We correct for this effect by applying additional weights to individual ChopStitch events.

\begin{figure}
\includegraphics[width=0.47\textwidth]{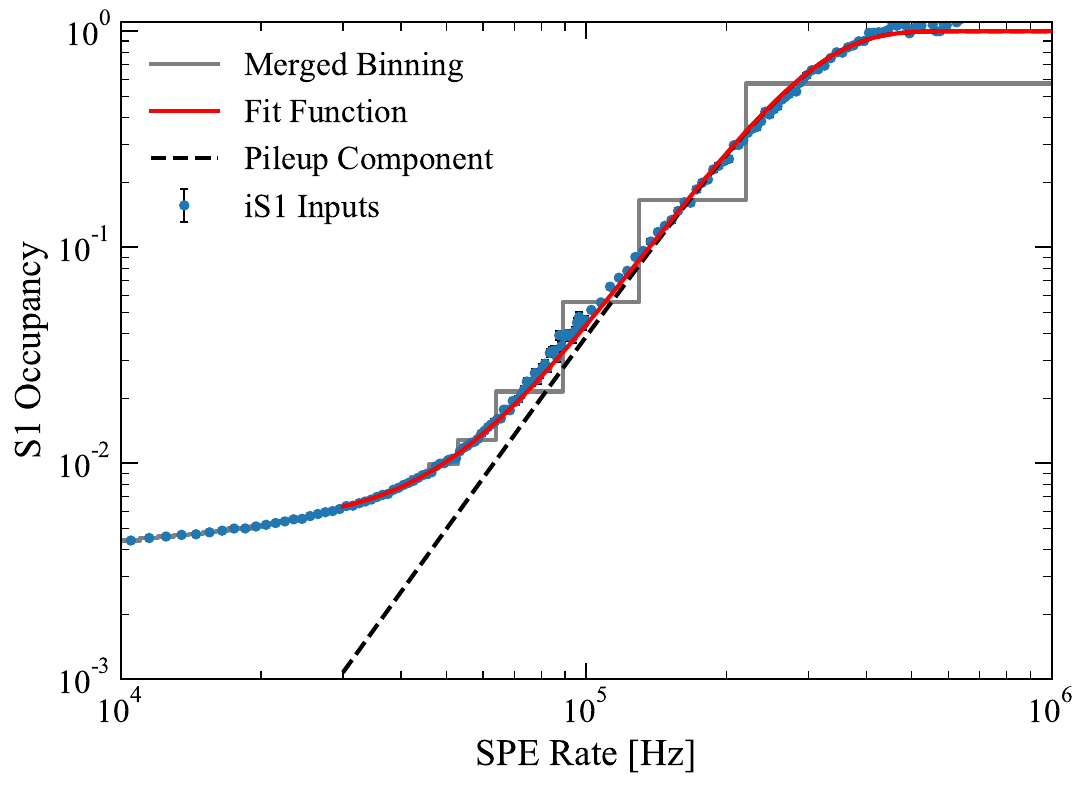}
\caption{\label{fig:MergedBinning} S1 occupancy as a function of SPE rate (blue points) compared to the average value in merged bins (gray histogram). Above 50 kHz, occupancy varies significantly within each bin, which indicates that input events at the highest(lowest) rates in those bins are under(over)-sampled. We fit Eqs.~\ref{eq:Occupancy} and~\ref{eq:RateCalc} to data (red line), with the non-pileup iS1 rate $c$ and effective S1 coincidence window $w$ as free parameters. The fitted pileup iS1 component (black dashed line) is also shown and is dominant above 100 kHz.}
\end{figure}

Correction factors are computed based on how likely input iS1 and iS2 events are to contribute to accidentals compared to the average within a merged SPE bin. In Fig.~\ref{fig:MergedBinning}, S1 occupancy (defined in Sec.~\ref{sec:Pairing}) as a function of SPE rate (blue points) is compared to the mean values in the final merged bins (gray histogram), showing that input events at the highest (lowest) SPE rates in each bin above 50 kHz are under (over)-sampled. The S1 occupancy can be expressed as
\begin{equation}
P_{\text{iS1}}(t) = 1 - \exp \left (-tr_{\text{iS1}} \right ),
\label{eq:Occupancy}
\end{equation}
where $t = 4.7$ ms is the length of a complete event window. We can additionally write
\begin{equation}
r_{\text{iS1}} = c + r_{spe}^3w^2 \exp \left ( -r_{spe}w \right ),
\label{eq:RateCalc}
\end{equation}
where $c$ is the non-pileup iS1 rate, $w$ is an effective coincidence window for S1 classification, and the second term represents the pileup iS1 rate. Using this form, we obtain a good two-parameter fit to data (red line), enabling us to compute the true S1 occupancy for arbitrary input events. We also plot the fitted contribution from pileup iS1s (black dashes), which is dominant above 100~kHz. Correction factors are assigned to each iS1 and iS2 input by dividing their fitted S1 occupancy by the average within the corresponding merged SPE bin.

An additional correction factor is applied to account for iS2s that are paired due to the incidental presence of a preceding iS1. S1 occupancy approaches 50\% at $r_{spe} \sim 260$ kHz, which means that approximately 1/4 of all iS2s at this rate will be missed by the selection criteria detailed in Sec.~\ref{sec:Pairing}. To emulate a representative sample of iS2s, a ``missing pulse" correction $f = 1/(1-P_{\text{iS1}}(t_{\text{iS2}}))$ is computed, where $t_{\text{iS2}}$ is the time before the iS2 contained in the event window. An equivalent correction for iS1s is found to be negligible due to relatively low iS2 rates, even in the highest-SPE rate bins. All three correction factors---iS1, iS2, and missing pulse $f$---are multiplied to obtain the total weight for each event. These weights are used to determine the effective number of accidental events satisfying all further selections.

\section{\label{sec:LowEnergyRecoilResults}Model-data comparisons} 
\subsection{\label{sec:Validations} Validation datasets}

\begin{figure*}
\centering
\begin{tabular}{l r r}
\raisebox{1cm}{\rotatebox{90}{\parbox{6cm}{\centering \large High-Rate UDTs}}} &
\includegraphics[width=0.45\textwidth]{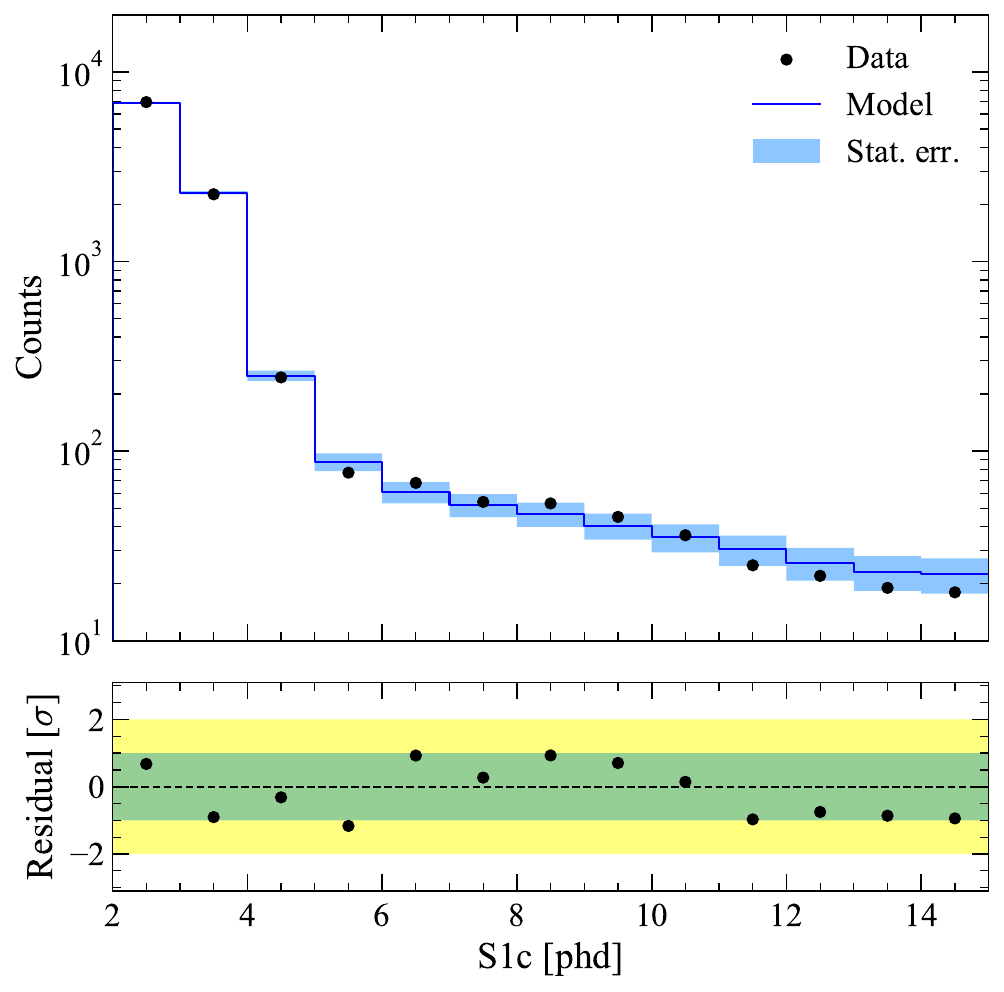} &
\includegraphics[width=0.45\textwidth]{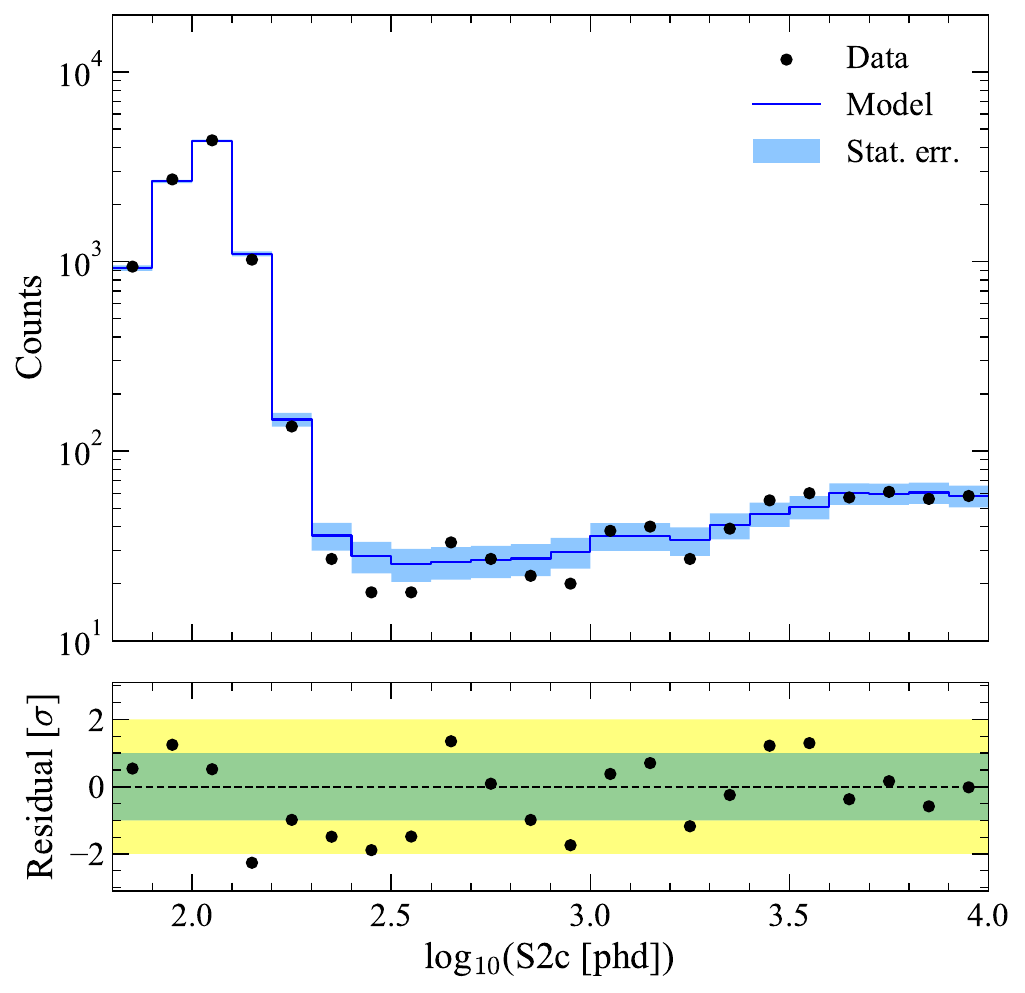}
\end{tabular}

\begin{tabular}{l r r}
\raisebox{1cm}{\rotatebox{90}{\parbox{6cm}{\centering \large AmLi UDTs}}} &
\includegraphics[width=0.45\textwidth]{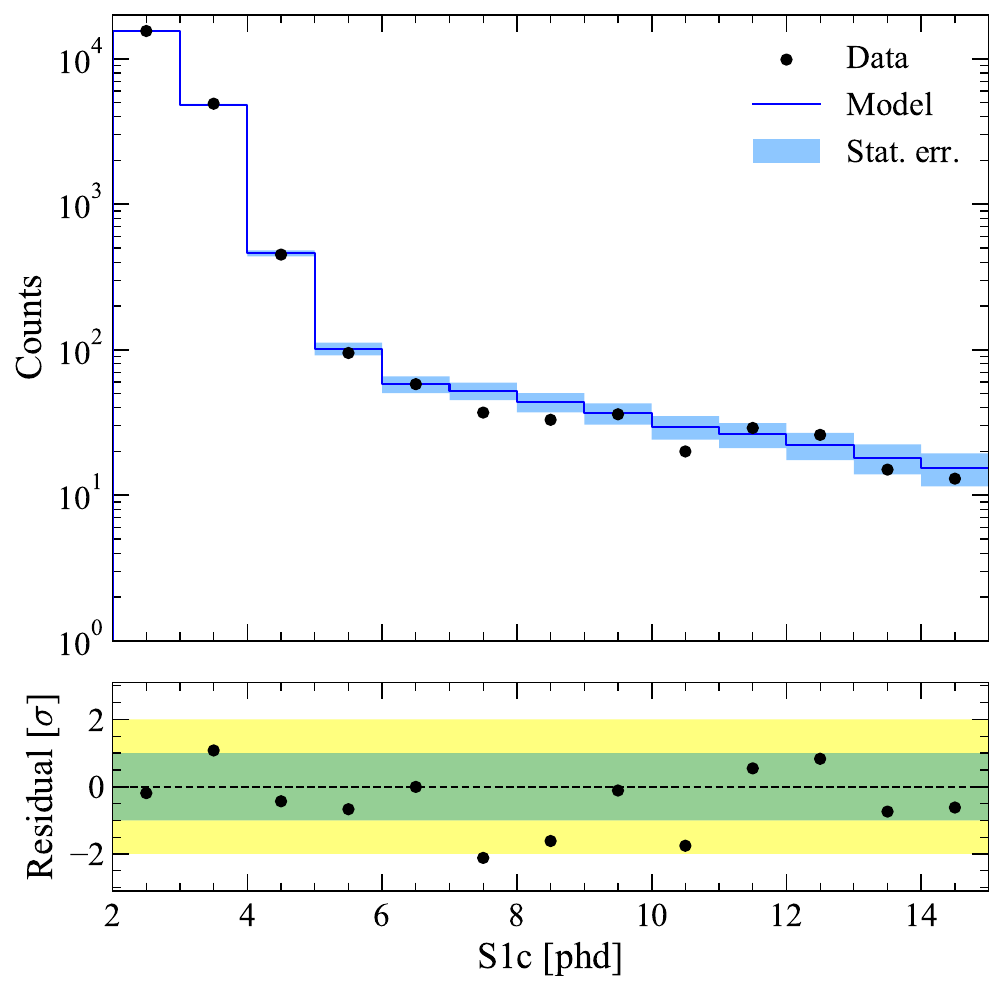} &
\includegraphics[width=0.45\textwidth]{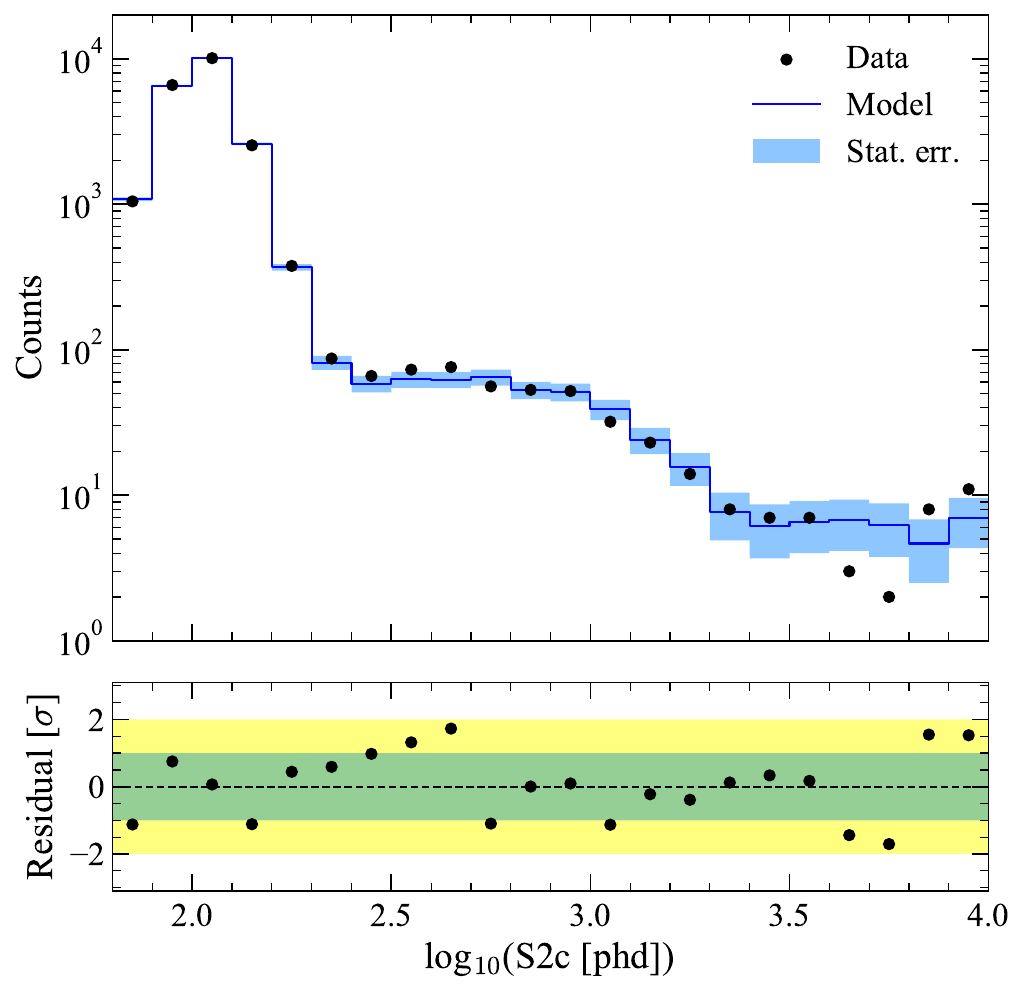}
\end{tabular}
\caption{\label{fig:validations}Agreement is shown between data and the UDT model for the high-rate (upper panel), and AmLi (lower panel) datasets for both S1c (left) and S2c (right). The black points depict the data and the blue line and band depict the model prediction and statistical uncertainty. The same minimal selection criteria was applied to all datasets, resulting in 9,870 UDT events remaining in the high-rate dataset and 21,250 in the AmLi dataset. Residual differences between the data and the model are displayed below each spectrum in units of $\sigma$. The statistical uncertainty of the model is indicated by the blue band. The S1c and S2c $p$-values for the high-rate validation are  0.82 and 0.15, respectively, and 0.30 and 0.44, respectively, for the AmLi validation.}
\end{figure*}

We applied the accidental background modeling technique, detailed in Sec.~\ref{sec:Model} and Sec.~\ref{sec:Application}, to three independent datasets to validate the procedure. Two of these validations utilized UDT events, which provided a sample of pure accidentals, while the third validation focused directly on PDT accidental coincidence events.

For each validation the expected number of UDT accidental events is scaled to the number of UDT events in the corresponding real dataset after a minimal set of cuts. The chosen S1c range is equivalent to the WS2025 ROI (2-15 phd) and the chosen S2 range corresponds to log$_{10}$(S2) $<$ 4.0. This defines the “normalization” point of the accidental model.

The number of predicted UDT accidental events after data-quality cuts, $n_u$, is then given by:
\begin{equation}
n_u = n F_u
\label{eq:accidental_scaling_UDT}
\end{equation}
where $n$ is the observed number of UDT events at the normalization point, and $F_u$ is the survival fraction of UDT events as obtained from the model.

The number of predicted PDT accidental events after data-quality cuts, $n_p$, is given by:
\begin{equation}
n_p = n \left(\frac{N_P}{N_U}\right)F_P
\label{eq:accidental_scaling}
\end{equation}
where $N_P/N_U$ is the ratio of modeled PDT to UDT events at the normalization point, and $F_p$ is the survival fraction of PDT events from the model.

The uncertainty on the expected number of accidental events is due to the Poisson uncertainty on $n$, $\sigma_{n}$, and a binomial uncertainty associated with $F_P$, $ \sigma_{F_P}$. The computation of this second term, detailed in the Appendix, accounts for repetition and post-production weighting of unique iS1/iS2 input events.

The first validation evaluates the model performance in elevated SPE and SE rate environments. We performed this ``high-rate" validation using events that directly followed large progenitors and were removed from the nominal analysis as described in Sec.~\ref{sec:ACSources}. This dataset has an average SPE rate of 85 kHz and SE rate of 232 Hz, corresponding to increases by factors of 6 and 3, respectively, compared to the nominal dataset. As a result, these accidental events are primarily composed of pileup S1s (from SPEs) and pileup S2s (from SEs). Comparisons between the UDT model and data are shown in the top panel of Fig.~\ref{fig:validations}. The model provides a good description of the spectra, with $p$-values of 0.82 and 0.15 for S1c and S2c, respectively. Comparisons were also performed both within and below the ROI (S2 $<$ 3.5$e^-$), where we expect the majority of S2s to be from SE pileup. In all cases, the model accurately describes the spectra, with $p$-values $>$ 0.05.

\begin{figure}
\includegraphics[width=0.45\textwidth]{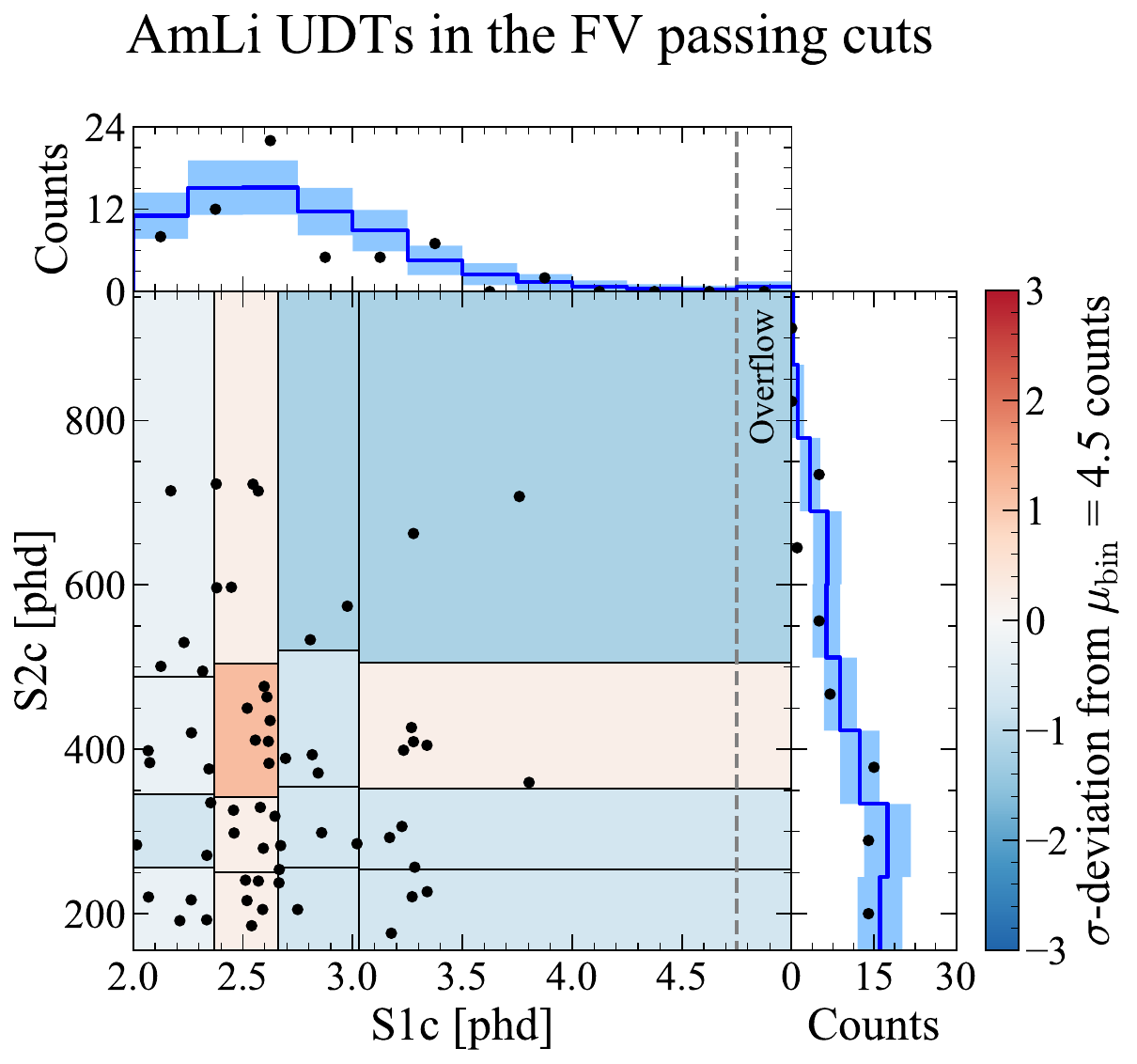}
\caption{\label{fig:Amli Gof after cuts} Data-model agreement for accidental UDT events in the ROI after all cuts for the AmLi validation dataset in $\{$S1c, S2c$\}$, with 1D projections. The underlying color plot shows good data-model agreement in units of $\sigma$. Four equiprobable bins were defined such that in each, the model predicts 4.5
events. The black dots correspond to the data, and the blue
line and band represent the accidental model prediction and combined
statistical and systematic uncertainties. The $p$-values in S1c,
S2c and $\{$S1c, S2c$\}$ are 0.04, 0.16, and 0.94, respectively. After applying the Holm-Bonferroni correction to account for multiple hypothesis testing with independent datasets \cite{Holm-Bonferroni}, these tests pass the 0.05 significance threshold.}
\end{figure}

The second validation leverages an americium-lithium (AmLi) neutron calibration dataset~\cite{Sazzad_2023,Aalbers_2024}, which contains a large number of low-energy nuclear recoils ($<$ 1.5~MeV). In cases where an S1 was merged with an S2 due to short drift times, or failed the 3-fold PMT coincidence requirement, a high rate of iS2 signals was generated. Model predictions are compared to observed UDT data at the normalization point in Fig.~\ref{fig:validations}, and after all WS2025 pulse-based cuts in Fig.~\ref{fig:Amli Gof after cuts}. After all cuts, accidental statistics are 7 times greater than the WS2025 UDT sample. The model describes the data well both before and after all cuts were applied. All $p$-values remain above the Holm-Bonferroni-adjusted significance thresholds at the 0.05 level, accounting for multiple hypothesis tests across the independent validation datasets \cite{Holm-Bonferroni}.



\begin{figure}
\centering
\includegraphics[width=0.45\textwidth]{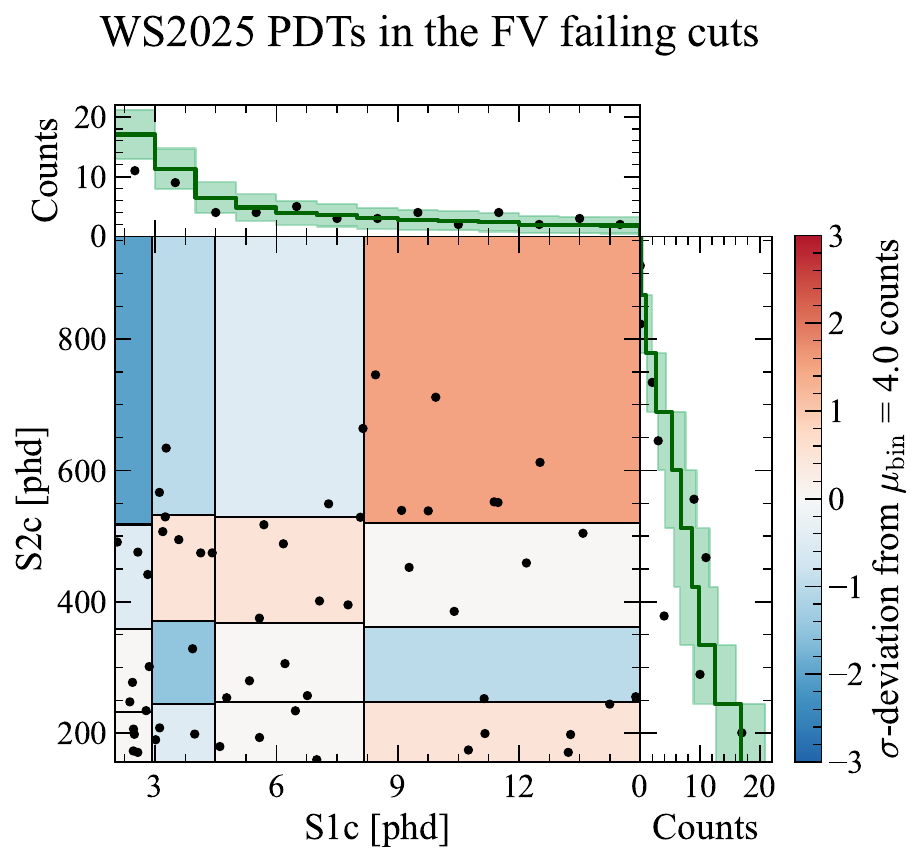}
\caption{Data-model agreement for an accidental-rich PDT dataset. Events failing S1 and S2 pulse-based cuts within the ROI and FV for the WS2025 dataset are shown in $\{$S1c, S2c$\}$, with additional 1D projections. The underlying color plot shows good data-model agreement in units of $\sigma$. Four equiprobable bins were defined such that in each, the model predicts 4.0 events. A $^{8}$B  CE$\nu$NS component was included in the model to account for the 3.3 events expected to fail the S1 and S2 cuts. The total model prediction is shown in green, with the band corresponding to the models' combined statistical and systematic uncertainties. The black points correspond to the data. The $p$-values in S1c, S2c and $\{$S1c, S2c$\}$ are 0.94, 0.36 and 0.37 respectively. 
\label{fig:nominal-results-PDT}}
\end{figure}

The final validation compares the model prediction for PDT accidental coincidences to that observed in the WS2025 dataset. To produce a sample of predominantly accidental PDT events, we required events to fail specific pulse-based cuts used in the WS2025 analysis~\cite{akerib2025searcheslightdarkmatter}, following a method similar to Ref.~\cite{XENONB82024}. Although these cuts are optimized to target accidentals within the WS2025 ROI~\cite{akerib2025searcheslightdarkmatter}, we still expect $3.3_{-1.1}^{+1.4}$ $^{8}$B CE$\nu$NS events ($\sim$7$\%$) to fail them. The asymmetric uncertainty, as described in detail in~\cite{akerib2025searcheslightdarkmatter} and~\cite{NRyields}, comes from the systematics associated with the nuclear yields and fluctuations modeling, the detection uncertainties, and the flux uncertainty. Using Eq.~\ref{eq:accidental_scaling}, the model predicts 60.7 accidentals in this dataset, resulting in a total prediction of 64.0$^{+1.6}_{-1.3}$ events. The observed value of 56 events was consistent within 1$\sigma$ from the predicted value. Good agreement between the data and model can be seen in Fig.~\ref{fig:nominal-results-PDT}, with $p$-values of 0.94, 0.36 and 0.37 in S1c, S2c and $\{$S1c, S2c$\}$, respectively. Additionally, the PDT to UDT ratio, $N_P/N_U$, as used in Eq. \ref{eq:accidental_scaling} was found to be consistent between the model and data. 

Goodness-of-fit tests using a binned Poisson statistics likelihood ratio comparing the data and model prediction in binned S1c, S2c, and $\{$S1c, S2c$\}$ distributions were conducted for each comparison with a given dataset. 
After applying the Holm-Bonferroni correction to account for multiple hypothesis testing with independent datasets, and therefore the increased probability of failure \cite{Holm-Bonferroni}, the combination of our high-rate UDTs, AmLi UDTs, and WS2025 PDTs shows no inconsistency between model and data. Additional comparisons between the total number of predicted events and those observed are summarized in Table \ref{tab:Validations}. All differences were found to be less than 2$\sigma$.

\begin{table*}[t]
\caption{\label{tab:Validations}Comparison of the observed and expected numbers of accidental events for the high-rate and AmLi validation datasets, as well as for the nominal WS2025 dataset. Comparisons are shown both within the WS2025 ROI and below the S2 ROI ($<$ 3.5 e$^-$), before and after the application of all data quality cuts. The quoted uncertainties on the expected counts are the model survival fraction uncertainties $\sigma_{F_P}$.}
\begin{ruledtabular}
\begin{tabular}{ccccc}

Validation&Data quality cut stage&Observed&Expected&Difference ($\sigma$)\\
\hline \\[-1.0em]
\multirow{4}{*}{High-rate UDTs}&ROI prior&169&180.6 $\pm$ 3.8&-0.84\\ 
&Below ROI prior&9152&9139.6 $\pm$ 13.0&+0.43\\  
&ROI post&8&11.6 $\pm$ 0.8&-1.03\\
&Below ROI post&2270&2189.9 $\pm$ 14.2&+1.83\\ \hline \\[-1.0em]
\multirow{4}{*}{AmLi UDTs}&ROI prior&449&423.5 $\pm$ 9.9&+1.12\\ 
&Below ROI prior&20646&20660.0 $\pm$ 18.3&-0.47\\  
&ROI post&61&72.5 $\pm$ 3.6&-1.24\\
&Below ROI post&2795&2761.0 $\pm$ 10.9&+0.68\\ 
\hline \\[-1.0em]
\multirow{1}{*}{WS2025 PDTs} &ROI \& FV failing cuts&56&64.0$^{+1.6}_{-1.3}$&-1.04\\
\hline \\[-1.0em]
\multirow{5}{*}{WS2025 UDTs} &Below ROI prior&2107&2105.7 $\pm$ 3.1&+0.06\\  
&ROI post&9&6.8 $\pm$ 0.32&+0.86\\
&Below ROI post&427&437.6 $\pm$ 7.9&-0.51\\
&ROI prior&139& 130.6 $\pm$ 1.4 &+0.74\\ 

\end{tabular}
\end{ruledtabular}
\end{table*}


\subsection{\label{sec:Validations} WS2025 model}

The stable detector fields throughout WS2025 enabled the use of a single unified accidental coincidence model. We derived the model from $\text{417}$ live days of data collected between $\text{March 2023}$ and $\text{April 2025}$. The final ChopStitch dataset comprised a total of $\text{160}$ million synthetic events (Sec.~\ref{sec:Pairing}), of which $\text{30}\%$ were classified as SS events.

\begin{figure}
\centering
\includegraphics[width=.45\textwidth]{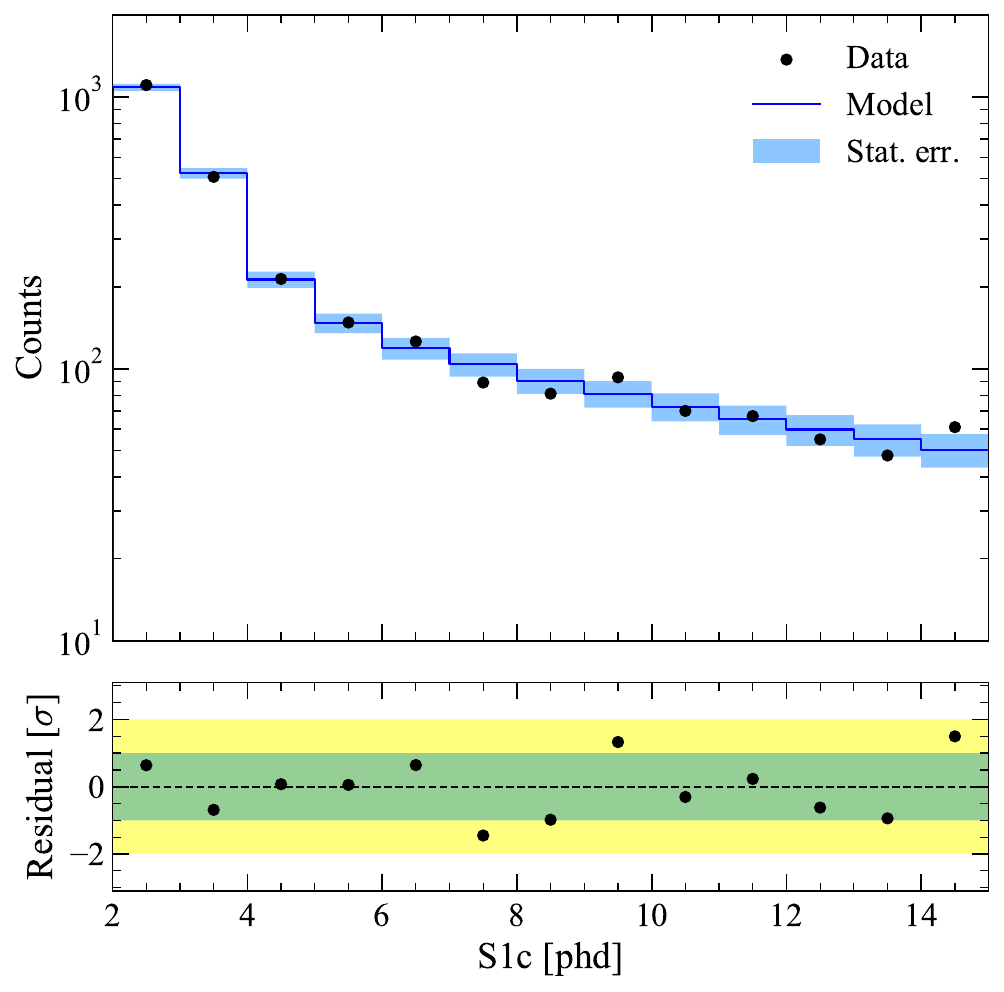}
\qquad
\includegraphics[width=.45\textwidth]{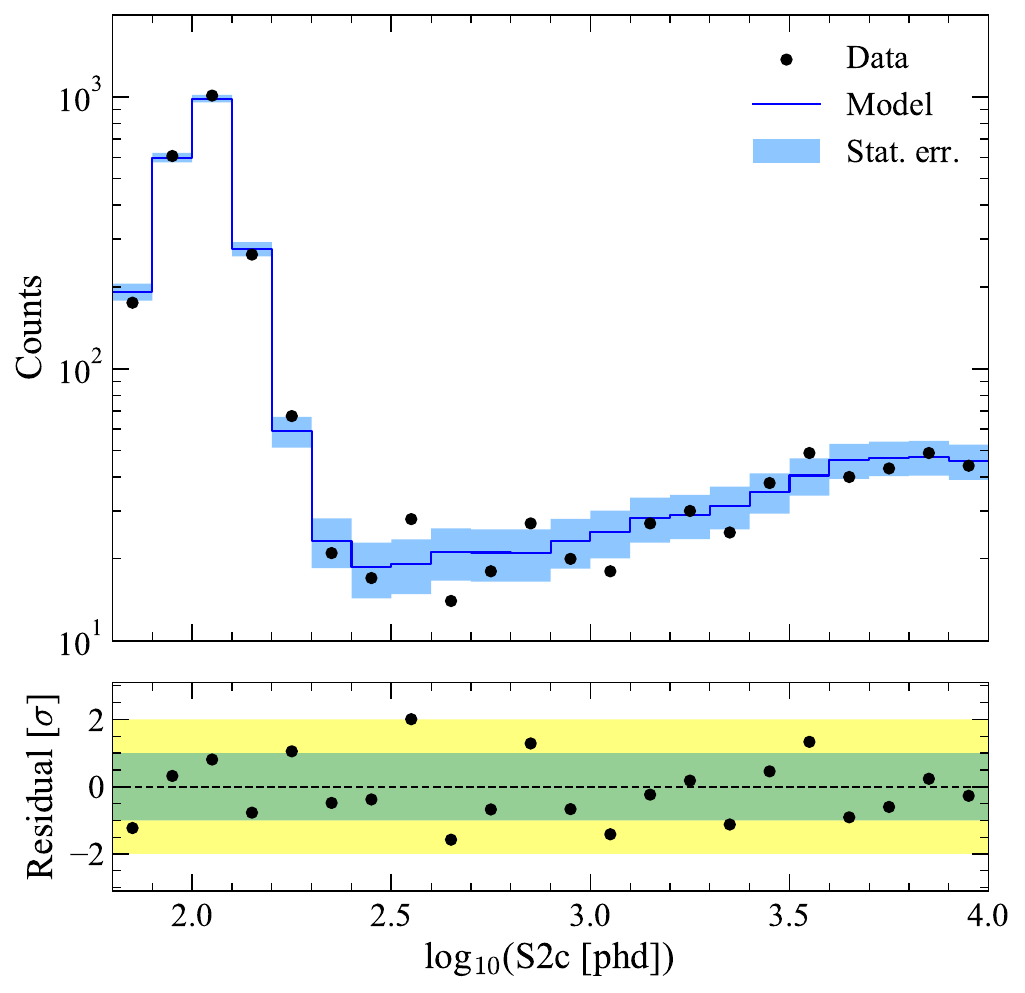}
\caption{Agreement between data (black points) and the UDT model (blue line/band) for the nominal WS2025 dataset in S1c (top) and S2c (bottom). A minimal, identical set of selection criteria is applied to both the model and the data to maximize statistical power. Residual differences between the data and the model are displayed below each spectrum in units of $\sigma$. The statistical uncertainty of the model is indicated by the blue band. The achieved $p$-values for the S1c and S2c comparisons are 0.72 and 0.59, respectively.
\label{fig:nominal-results-1D-plots}}
\end{figure}

We normalized the accidental model using the UDT control region and found excellent agreement with the WS2025 UDT data (Fig.~\ref{fig:nominal-results-1D-plots}). The p-values are 0.72 and 0.59 in S1c and S2c respectively. Although the WS2025 ROI truncates the S1c spectrum at its upper and lower bounds, the modeled S2c spectrum agrees across a broad range of signal areas. This extends from 1.5$e^-$ ($\sim$67 phd), where high-rate backgrounds have the greatest impact, up to signal sizes of hundreds of electrons.

We calculate a predicted accidental coincidence background of $6.55 \pm 0.29$ events for the WS2025 analysis using Eq.~\ref{eq:accidental_scaling}. This result includes a 4.4$\%$ total relative uncertainty, derived by summing the individual contributions from $\sigma_n$ (1.9$\%$ relative error) and $\sigma_{F_P}$ (3.9$\%$ relative error) in quadrature. Maximizing the number of UDT events at the normalization point reduces the uncertainty $\sigma_n$. The larger contribution to the total uncertainty arises from the binomial uncertainty associated with the model survival fraction $ \sigma_{F_p}$. We investigated other potential sources of systematics, including the choice of the normalization range, disagreement after cut application, and disagreement in the ratio of PDT to UDT events. We found no evidence of mismodeling from these sources.

\subsection{\label{sec:Impact} Impact of environment-matched pairing}

\begin{figure}
\includegraphics[width=0.47\textwidth]{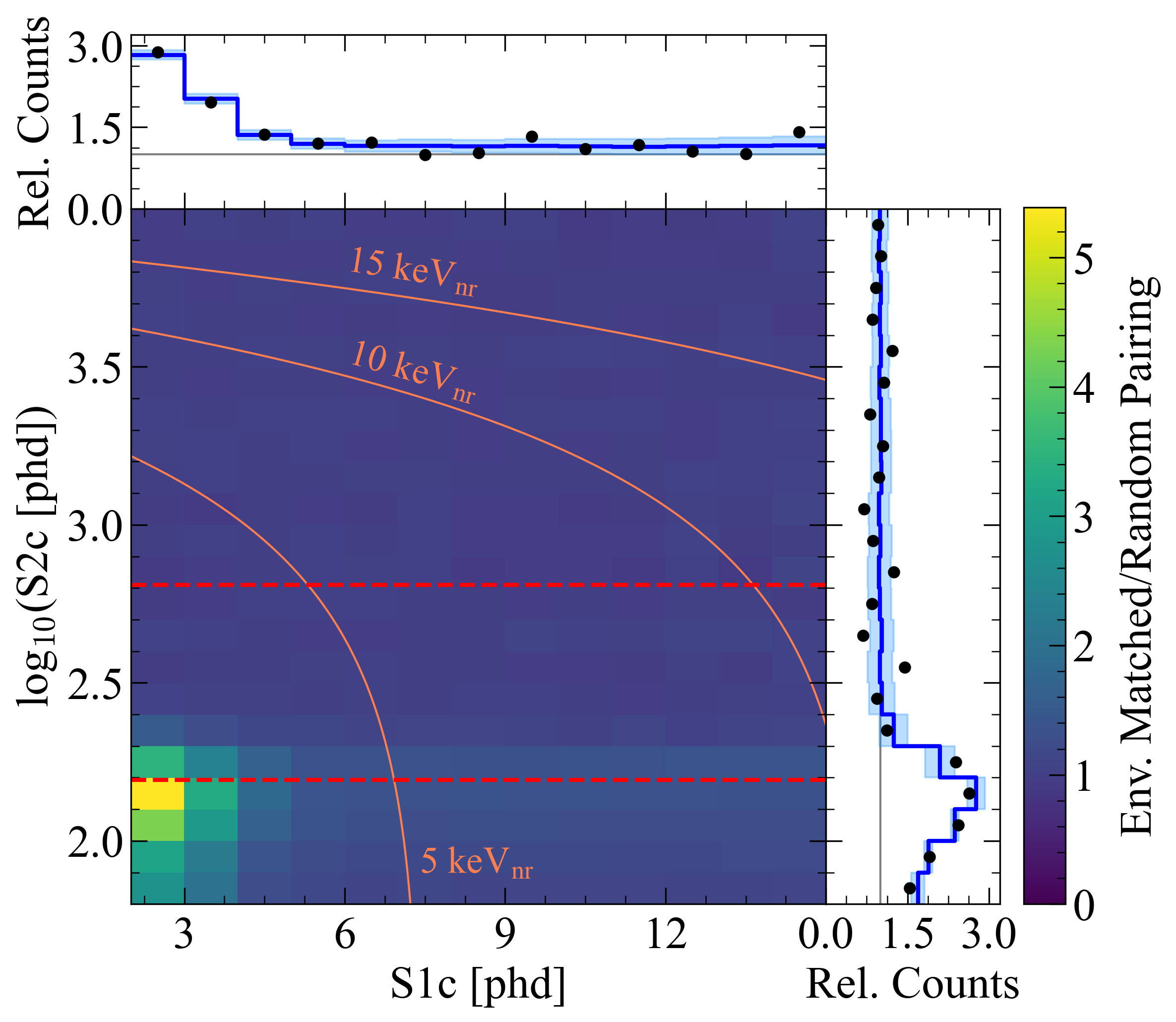}
\caption{\label{fig:Uncorr_comparison} Ratio of counts at the normalization point predicted by the accidentals model described in this paper to a model constructed with random pairing using identical iS1 and iS2 inputs, shown in $\{$S1c, S2c$\}$ with additional 1D projections. Orange lines indicate relevant energy contours, and red dashed lines bound the region 3.5$e^-$~$<$~S2c~$<$~14.5$e^-$, which roughly corresponds to the WS2025 ROI. The spectral shape of WS2025 UDT events (black points) is shown to agree with our model as in Fig.~\ref{fig:nominal-results-1D-plots}. Predictions differ by up to a factor of 3.5 near the lower bound of the ROI, which highlights the necessity of a model constructed with environment-matched pairing for the WS2025 analysis.}
\end{figure}

To quantify the impact of environment-matched pairing on the predicted rate and spectral shape of accidentals in the WS2025 ROI, we generated a reference model using traditional random pairing of iS1s and iS2s. The input selection and event building procedures were identical to those described in Sec.~\ref{sec:Application}, and post-ChopStitch event weighting was not performed. The models are compared at the normalization point, with predicted counts equalized above S2c = 14.5$e^-$, where correlated variation in iS1 and iS2 rates due to instrumental effects is expected to be negligible. The ratio of predicted counts between the environment-matched and random-paired models for the extended S2c range is shown in Fig.~\ref{fig:Uncorr_comparison}, with the WS2025 ROI approximately bounded by the red dashed lines.

As indicated by the 1D projection in S2c, the shapes of the models agree for log$_{10}$(S2c) $>$ 2.5, which corresponds to approximately 7$e^-$. This agreement extends to the ROI employed in LZ's recent search for dark matter in an extended energy window~\cite{LZ:2026axp}, which has a lower S2 bound of 14.5$e^-$. Below 7$e^-$, the environment-matched model predicts substantially more accidental events, in agreement with WS2025 UDT data (black points, recast from Fig.~\ref{fig:nominal-results-1D-plots}).  Small iS1s and iS2s of instrumental origin are preferentially paired, as discussed in Sec.~\ref{sec:TimeDep}, to produce an excess of accidentals with equivalent energies below $5 \text{ keV}_\text{nr}$. In total, the environment-matched model predicts 31\% more accidentals in the WS2025 ROI than the random-pairing model. This result highlights the necessity of environment-matched pairing for the WS2025 analysis, both to obtain an accurate spectral shape in the ROI, as well as utilize the S2 $<$ 3.5$e^-$ sideband to maximize the number of UDT events and thus more tightly constraint the data-model normalization factor.

\section{\label{sec:Summary} Summary} 
Accidental coincidences of S1 and S2 pulses from separate energy depositions and instrumental effects constitute a major background in LXe TPCs, dominating near-threshold searches such as low-mass dark matter and CE$\nu$NS, while heavily overlapping the signal region in standard WIMP searches. In this paper, we have introduced a robust, data-driven methodology to accurately model accidentals in the near-threshold ROI by accounting for the correlated time variation in $\text{iS1}$ and $\text{iS2}$ rates, which is driven by the detector SPE and SE rates. This technique, which moves beyond previous random pairing assumptions to account for these environmental fluctuations, was successfully applied to the LZ experiment's $5.7$ tonne-year science run, and has been validated with high statistics. These validations, primarily using a UDT control region and further stress-testing in high-rate datasets, demonstrate excellent spectral agreement with data across a broad range of S1 and S2 signal sizes. Furthermore, these validation studies demonstrate that the model framework is source-independent, accurately modeling accidental rates regardless of the origin of the isolated pulses and detector conditions. This confirms the model's fidelity and its ability to accurately predict the residual background, which was critical in enabling LZ to set world-leading light dark matter limits and perform a $^8$B CE$\nu$NS measurement~\cite{akerib2025searcheslightdarkmatter}. A potential future path for this work is to include spatially-dependent isolated rates in our accidentals model.


As LXe detectors push toward lower energy thresholds, a thorough understanding and accurate modeling of the accidental coincidence background is vital for achieving the lower energy thresholds targeted by these experiments and remains the current frontier for further sensitivity gains. The environment-matched pairing technique detailed in this paper is therefore essential and broadly applicable to all LXe experiments in the low-energy nuclear recoil regime.

\begin{acknowledgments}

The research supporting this work took place in part at the Sanford Underground Research Facility (SURF) in Lead, South Dakota. Funding for this work is supported by the U.S. Department of Energy, Office of Science, Office of High Energy Physics under Contract Numbers DE-AC02-05CH11231, DE-AC02-76SF00515, DE-AC52-07NA27344, DE-SC0008475, DE-SC0010004, DE-SC0010010, DE-SC0010072, DE-SC0011702, DE-SC0012447, DE-SC0012704, DE-SC0014223, DE-SC0015535, DE-SC0015910, DE-SC0018982, DE-SC0019066, DE-SC0019193, DE-SC0020216, DE-SC0025446, DE-SC0025629, DE-SC0026014, DE-SC0026544. This research was also supported by U.S. National Science Foundation (NSF) ; the UKRI’s Science \& Technology Facilities Council under award numbers ST/M003639/1, ST/R003181/1, ST/W000466/1, ST/W000490/1, ST/W000555/1, ST/W00058X/1, ST/W000628/1, ST/W000636/1, ST/X00600X/1, ST/X006050/1, UKRI2837, UKRI2840, UKRI2841, UKRI2842, UKRI2843, UKRI2844, UKRI2847, UKRI2851, UKRI2852; the Portuguese Foundation for Science and Technology (FCT) under award number PTDC/FIS-PAR/2831/2020; the Institute for Basic Science, Korea (budget number IBS-R016-D1); the Swiss National Science Foundation (SNSF) under award number 10001549; the European Union’s research and innovation programme Horizon Europe under the Marie Skłodowska-Curie grant agreement No 101209429. This research was supported by the Australian Government through the Australian Research Council Centre of Excellence for Dark Matter Particle Physics under award number CE200100008. We acknowledge additional support from the UK Science \& Technology Facilities Council (STFC) for PhD studentships and the STFC Boulby Underground Laboratory in the U.K., the GridPP~\cite{Ack1, Ack2} and IRIS Collaborations, in particular at Imperial College London and additional support by the University College London (UCL) Cosmoparticle Initiative, and the University of Zurich. We acknowledge additional support from the Center for the Fundamental Physics of the Universe, Brown University. K.T. Lesko acknowledges the support of the Royal Society, the Wolfson Foundation, and Brasenose College. This research used resources of the National Energy Research Scientific Computing Center, a DOE Office of Science User Facility supported by the Office of Science of the U.S. Department of Energy under Contract No. DE-AC02-05CH11231. We gratefully acknowledge support from GitLab through its GitLab for Education Program. Fermilab is managed by Fermi Forward Discovery Group, LLC, acting under Contract No. 89243024CSC000002. The University of Edinburgh is a charitable body, registered in Scotland, with the registration number SC005336. The assistance of SURF and its personnel in providing physical access and general logistical and technical support is acknowledged. We acknowledge the South Dakota Governor's office, the South Dakota Community Foundation, the South Dakota State University Foundation, and the University of South Dakota Foundation for use of xenon. We also acknowledge the University of Alabama for providing xenon. For the purpose of open access, the authors have applied a Creative Commons Attribution (CC BY) license to any Author Accepted Manuscript version arising from this submission. Finally, we respectfully acknowledge that we are on the traditional land of Indigenous American peoples and honor their rich cultural heritage and enduring contributions. Their deep connection to this land and their resilience and wisdom continue to inspire and enrich our community. We commit to learning from and supporting their effort as original stewards of this land and to preserve their cultures and rights for a more inclusive and sustainable future.

\end{acknowledgments}

\appendix*
\section{\label{sec:Appendix} Model survival fraction uncertainty}

We compute the uncertainty on the model survival fraction $F_P$, which we denote $\sigma_{F_P}$. Let $N_{P,0}$ be the effective (including post-production weights) number of model PDT events at the normalization point, and $N_{P,f}$ be the effective number after all cuts are applied; then the sample survival fraction $\hat{F}_P = N_{P,f}/N_{P,0}$.

We consider the fact that iS1 and iS2 input events may be used multiple times by the pairing procedure, resulting in groups of ChopStitch events with identical iS1s and/or iS2s all passing or failing a given cut. For simplicity, we assume that each cut targets either S1s or S2s. This produces a conservative error estimate since we do not allow duplicate ChopStitch events, so cuts based on a combination of S1 and S2 properties do not remove events as a group. After S1-based cuts, there are $N_{P,1}$ events remaining, so the S1 sample survival fraction is $\hat{F}_{S1} = N_{P,1}/N_{P,0}$. It follows that the conditional survival fraction of S2-based cuts after S1-based cuts is $\hat{F}_{S2|S1} = N_{P,f}/N_{P,1}$, and thus $\hat{F}_P = \hat{F}_{S1}\hat{F}_{S2|S1}$. For simplicity of notation, let $\hat{F}_{S1} = \hat{a}$ and $\hat{F}_{S2|S1} = \hat{b}$, with $\sigma_{a}$ and $\sigma_{b}$ the error on these quantities. Assuming $\hat{a}$ and $\hat{b}$ are independent with small fractional errors, we can write
\begin{equation}
\sigma_{F_P} = \hat{F}_P \sqrt{\left( \frac{\sigma_a}{\hat{a}}\right)^2 + \left( \frac{\sigma_b}{\hat{b}}\right)^2}
\label{eq:error_propagation}
\end{equation}
which is the familiar form for error propagation.

At the point of normalization, the ChopStitch dataset contains $n_1$ unique input iS1 events, each potentially repeated multiple times. In addition, each event has a post-production weight assigned to it. We compute a total effective weight $w_i$ for each input iS1 event by adding the post-production weights of all ChopStitch events containing that input. We also compute errors on the post-production weights for each ChopStitch event by assuming that the number of SPEs observed in the first ms of input iS1 and iS2 events follows a Poisson distribution. The total weight error $\sigma_{w_i}$ is computed by combining the relevant individual ChopStitch weight errors, accounting for correlation due to repeated use of input events.

We now define random variables $X_i$ with Bernoulli($\epsilon_i$) distributions; $\epsilon_i$ is the probability for each iS1 to be preserved by the S1-based cuts. In this framework,
\begin{align}
    a = \frac{\sum_{i = 1}^{n_1} w_i X_i}{\sum_i w_i},
\label{eq:a_def}
\end{align}
which can be simplified by normalizing the weights so that $\sum_i w_i = 1$. The quantity $\sum_i w_i$ does carry some uncertainty due to the individual $\sigma_{w_i}$; however, we assume that the fractional uncertainty of the sum is small and therefore neglect it. Expanding the variance of the product $w_iX_i$, we obtain
\begin{align}
    \sigma_a^2 = \sum_{i = 1}^{n_1} \left[ E[w_i]^2 \sigma_{X_i}^2 + \sigma_{w_i}^2 E[X_i]^2 + \sigma_{w_i}^2 \sigma_{X_i}^2\right].
\end{align}
However, it is not straightforward to estimate $E[X_i] = \epsilon_i$, since each event can only be sampled once. We assume that $\epsilon_i$ varies smoothly with the SPE rate of the input iS1 event, which we know affects the relative frequencies of iS1s of different physical origins. We compute $\epsilon$ for each merged SPE bin used in the pairing procedure, and assign the corresponding value to each event. $\sigma_{X_i}^2 = \epsilon_i(1 - \epsilon_i)$, so we can simplify to
\begin{align}
    \sigma_a^2 = \sum_{i = 1}^{n_1}\epsilon_i(1 - \epsilon_i)w_i^2 + \sum_{i = 1}^{n_1} \epsilon_i\sigma_{w_i}^2.
\label{eq:expanded_binomial}
\end{align}

We can proceed almost identically for iS2s. After S1-based cuts, there are $n_2$ unique iS2 events, each with total effective weight $w_j$. Adapting Eq.~\ref{eq:expanded_binomial} accordingly, we finally obtain $\hat{a} = 0.881$, $\sigma_a = 1.80\times10^{-3}$, $\hat{b} = 3.11\times10^{-3}$, and $\sigma_b = 1.21\times10^{-4}$, which gives $\sigma_{F_P}/\hat{F}_P = 3.9\%$ relative error. An equivalent procedure was employed to compute the model uncertainty in all validation regions, as presented in Table~\ref{tab:Validations}. We note that in practice, the second term of Eq.~\ref{eq:expanded_binomial} containing $\sigma_{w_i}^2$ is negligible, which justifies our exclusion of the weight normalization uncertainty in Eq.~\ref{eq:a_def}.

\bibliography{apssamp}

\end{document}